\documentclass[%
reprint,
superscriptaddress,
showkeys,
showpacs,preprintnumbers,
amsmath,amssymb,
aps,
prb,
]{revtex4-2}

\usepackage{graphicx}
\usepackage{dcolumn}
\usepackage{bm}
\usepackage{amsmath}
\usepackage{upgreek}
\usepackage{hyperref}

\begin{document}
	

\title{Angle-robust, helicity-selective second-harmonic generation in 3R-MoS$_2$ chiral flatband metasurfaces}

\author{Jin Zhang}
\affiliation{School of Information Engineering, Nanchang University, Nanchang 330031, China}
\affiliation{Jiluan Academy, Nanchang University, Nanchang 330031, China}

\author{Huifu Qiu}
\email{huifuqiu@smail.nju.edu.cn}
\affiliation{National Laboratory of Solid-State Microstructures and College of Engineering and Applied Sciences, Nanjing University, Nanjing 210093, China}

\author{Xinyao Wu}
\affiliation{School of Information Engineering, Nanchang University, Nanchang 330031, China}
\affiliation{Jiluan Academy, Nanchang University, Nanchang 330031, China}

\author{Yangguang Xing}
\affiliation{Department of Precision Machinery and Precision Instrumentation, University of Science and Technology of China, Hefei 230027, China}

\author{Jingyi Chen}
\affiliation{School of Information Engineering, Nanchang University, Nanchang 330031, China}
\affiliation{Jiluan Academy, Nanchang University, Nanchang 330031, China}

\author{Meibao Qin}
\affiliation{School of New Energy and Vehicle Engineering, Nanchang Institute of Science and Technology, Nanchang 330108, China}

\author{Tingting Liu}
\email{ttliu@ncu.edu.cn}
\affiliation{School of Information Engineering, Nanchang University, Nanchang 330031, China}

\author{Shuyuan Xiao}
\email{syxiao@ncu.edu.cn}
\affiliation{School of Information Engineering, Nanchang University, Nanchang 330031, China}

\begin{abstract}
Chiral nonlinear metasurfaces enable helicity-selective frequency conversion by leveraging asymmetric coupling to left-handed (LCP) and right-handed circularly polarized (RCP) light alongside the local field enhancement of high-$Q$ resonances. However, strong angular dispersion in such resonances induces detuning at a fixed pump wavelength, hindering angle-robust operation. To address this limitation, we propose a dual-Z-shaped 3R-MoS$_2$ metasurface supporting chiral flatband resonances. By doubling the lattice period, a low-dispersion guided mode near the $X$ point is folded into the radiation continuum near the $\Gamma$ point, forming a Brillouin zone folding-induced bound state in the continuum that evolves into a high-$Q$ chiral flatband resonance upon symmetry breaking. As the incident angle increases from $0^\circ$ to $10^\circ$, the resonant wavelength shifts by only $\sim 0.1$ nm while the $Q$ factor remains nearly constant. The second-harmonic generation efficiency under RCP excitation is three orders of magnitude higher than that under LCP excitation and four orders of magnitude greater than that of an unpatterned film, achieving a nonlinear circular dichroism approaching unity. Notably, this helicity selectivity stems from intrinsic structural symmetry breaking, relaxing azimuthal alignment requirements. These results offer a pathway toward angle-robust, helicity-selective nonlinear metadevices for compact integrated photonics, chiral sensing, and quantum optics applications.
\end{abstract}

\maketitle


\section{Introduction}

Chiral metasurfaces exploit subwavelength geometry to elicit distinct optical responses to left-handed (LCP) and right-handed circularly polarized (RCP) light~\cite{Shi2022Ref01,Chen2023Ref02}. Unlike linear optics, which merely selects or manipulates polarization at the incident frequency, chiral nonlinear metasurfaces map input polarization onto newly generated frequencies, where the higher-order dependence on local electromagnetic fields further amplifies the contrast between opposite handedness~\cite{Koshelev2023Ref06}. This synergy enables high-contrast, helicity-selective harmonic generation~\cite{Koshelev2023Ref05,Xu2024Ref08} and nonlinear wavefront engineering~\cite{Kruk2022Ref09,Hu2026}. Because subwavelength interaction lengths intrinsically constrain conversion efficiency, recent studies have turned to guided-mode resonances~\cite{Zheng2022Ref12,Qu2022Ref13}, Mie resonances~\cite{Fedotova2020Ref14,Ma2021Ref15}, and bound states in the continuum (BICs)~\cite{Koshelev2019Ref17,Liu2019Ref18,Liu2025} to boost local fields and enhance harmonic output. Through tailored symmetry breaking, such high-$Q$ modes can asymmetrically couple to opposite circular polarizations~\cite{Gorkunov2020Ref03,Zhang2024,Li2025Ref25,Hu2026a}. However, their narrow linewidths leave them highly vulnerable to angular detuning. Once the angle-induced spectral shift approaches the linewidth, fixed-wavelength enhancement drops sharply~\cite{Zang2024Ref23,Sun2025Ref22}. Therefore, suppressing angular dispersion while preserving efficient coupling to the target circular polarization is essential for realizing angle-robust, helicity-selective nonlinear conversion.

Rhombohedrally stacked molybdenum disulfide (3R-MoS$_2$) offers an ideal material platform for nonlinear optics, combining a high refractive index with a large second-order nonlinear susceptibility to act as both an optical resonator and a nonlinear medium~\cite{Zograf2024Ref27,Peng2025Ref33,Ling2025Ref30,Fan2025}. Its broken inversion symmetry persists from multilayers to bulk crystals, permitting larger interaction volumes without sacrificing second-order activity. On this platform, geometric engineering provides the required helicity selectivity~\cite{Zhu2026Ref34}, and chiral quasi-BICs have already enabled circular-polarization-selective second-harmonic generation (SHG)~\cite{Wang2025Ref35}, yet pairing high $Q$ with chirality alone does not prevent angular detuning unless the band dispersion is engineered. Brillouin zone folding-induced BICs (BZF-BICs) recently opened new degrees of freedom to co-design high-$Q$ modes and band dispersion~\cite{Overvig2020Ref37,Wang2023Ref36,Qiu2025,Zhang2026,Sun2026Ref24}, with demonstrated utility in nonlinear wave mixing~\cite{Qin2025Ref38} and light--matter coupling in van der Waals metasurfaces~\cite{Yue2025Ref39,Si2026}. However, exploiting BZF-BICs to achieve angle-robust, helicity-selective SHG remains largely unexplored.

In this work, we propose a dual-Z-shaped 3R-MoS$_2$ metasurface supporting chiral flatband resonances for angle-robust, helicity-selective SHG. A size asymmetry between adjacent Z-shaped nanopillars doubles the lattice period and folds a flat guided mode into the radiation continuum to form a BZF-BIC. Additional periodic perturbations then open a controlled radiation channel, yielding a high-$Q$ chiral quasi-BZF-BIC accessible from the far field. Numerical simulations show that as the incident angle increases from $0^\circ$ to $10^\circ$ in the $y$--$z$ plane, the resonant wavelength shifts by only $\sim 0.1$~nm and the $Q$ factor remains steady near $4.3 \times 10^3$. Far-field polarization maps and azimuthal scans confirm that the chirality stems from intrinsic structural symmetry breaking rather than a specific azimuthal incidence angle, and the same helicity preference holds across the entire investigated range, relaxing alignment constraints. Under RCP excitation at resonance, the SHG efficiency exceeds that of an unpatterned 3R-MoS$_2$ film by roughly four orders of magnitude, with nonlinear circular dichroism (CD) approaching unity. This design unifies low dispersion, high-$Q$ enhancement, and intrinsic chirality on one platform, offering a practical route toward compact, helicity-selective nonlinear devices.

\section{High-$Q$ chiral flatband resonances in 3R-MoS$_2$ metasurfaces}

\begin{figure*}[htbp]
\centering
\includegraphics[width=1.0\linewidth]{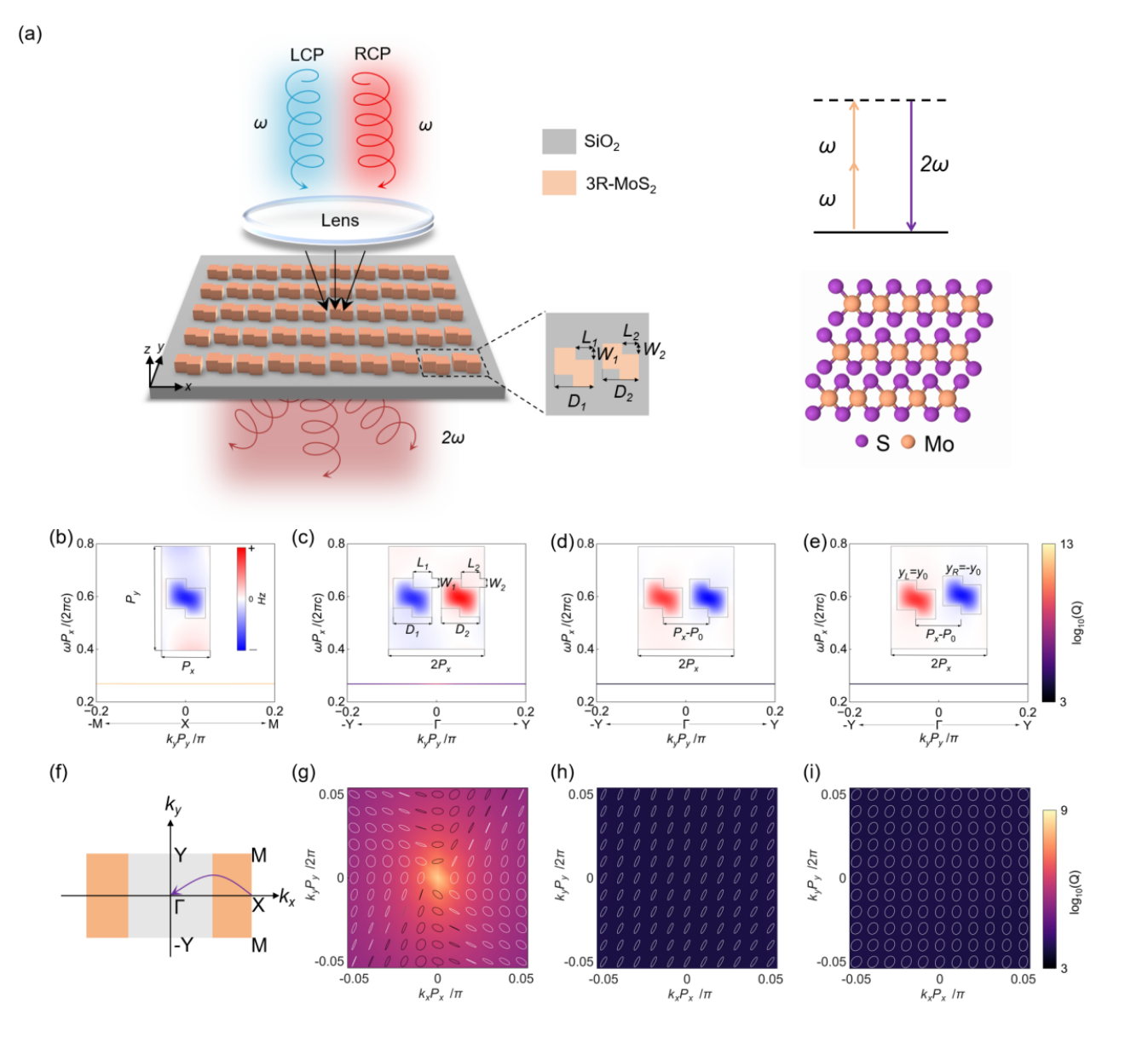}
\caption{\small Formation mechanism of the chiral flatband resonance in the dual-Z-shaped 3R-MoS$_2$ metasurface. (a) Schematic of the 3R-MoS$_2$ metasurface on a SiO$_2$ substrate driving second-harmonic generation under circularly polarized excitation. Insets depict the supercell geometry, the SHG energy-level diagram, and the 3R-MoS$_2$ crystal structure. (b) Original unit cell and its flat TE-like guided-mode band along the $-M\text{--}X\text{--}M$ direction. (c) Doubling the lattice period folds the flat guided mode near the original $X$ point into the vicinity of the new $\Gamma$ point, forming a BZF-BIC. (d) Introducing a lateral spacing perturbation $P_0$ opens a radiation channel to yield a high-$Q$ quasi-BIC. (e) Applying a longitudinal offset ($y_L = y_0$, $y_R = -y_0$) produces a chiral quasi-BIC. Insets in (b)--(e) show the corresponding unit cells and $H_z$ field distributions in the $x\text{--}y$ plane, with band colors representing $\log_{10}(Q)$. (f) Schematic of Brillouin zone folding. (g)--(i) Far-field polarization maps and $Q$-factor distributions around the $\Gamma$ point corresponding to (c)--(e). Ellipses represent local polarization states, with white and black denoting right-handed and left-handed polarizations, respectively, and the background color indicating $\log_{10}(Q)$.}
\label{fig:1}
\end{figure*}

Figure~\ref{fig:1}(a) illustrates the proposed dual-Z-shaped 3R-MoS$_2$ metasurface resting on a SiO$_2$ substrate. Because 3R-MoS$_2$ lacks inversion symmetry, pumping the metasurface with circularly polarized light at frequency $\omega$ drives second-harmonic emission at $2\omega$, as depicted in the right insets. Its linear optical constants are provided in Section S1 of the Supplemental Material~\cite{SM}, as experimentally measured in~\cite{Munkhbat2022Ref28}. Each supercell comprises two Z-shaped nanopillars of slightly different dimensions, arranged with periods $2P_x=840\,\mathrm{nm}$ and $P_y=900\,\mathrm{nm}$ along the $x$ and $y$ directions, respectively, and a uniform height of $H=755\,\mathrm{nm}$. Each nanopillar is formed by carving a pair of diagonally opposite rectangular notches from a square block. For the left nanopillar, the outer side length is $D_1=340\,\mathrm{nm}$, with notch length $L_1=165\,\mathrm{nm}$ and width $W_1=80\,\mathrm{nm}$, while the corresponding dimensions for the right nanopillar are $D_2=335\,\mathrm{nm}$, $L_2=160\,\mathrm{nm}$, and $W_2=75\,\mathrm{nm}$. Details of the numerical modeling and simulation setup are given in Section S2 of the Supplemental Material~\cite{SM}.

To realize a chiral flatband resonance, we employ a supercell design based on Brillouin zone folding. As shown in Fig.~\ref{fig:1}(b), the original lattice of period $P_x$ supports a TE-like guided mode exhibiting flat dispersion along the $-M\text{--}X\text{--}M$ direction. Prior to introducing the size perturbation, adjacent Z-shaped nanopillars have identical geometrical dimensions, i.e., \(D_1=D_2\), \(L_1=L_2\), and \(W_1=W_2\), with a lattice period of \(P_x\) along the \(x\) direction. Alternating the dimensions of the nanopillars along the \(x\) direction such that \(D_1\neq D_2\), \(L_1\neq L_2\), and \(W_1\neq W_2\) breaks the original translational symmetry and doubles the lattice period to \(2P_x\). This folds this flat guided mode near the $X$ point into the radiation continuum near the $\Gamma$ point, mapping the band path from $-M\text{--}X\text{--}M$ to $-Y\text{--}\Gamma\text{--}Y$ in Figs.~\ref{fig:1}(c) and 1(f). In the absence of a lateral spacing perturbation, the out-of-plane magnetic field $H_z$ retains even $C_2$ symmetry within the unit cell. This symmetry mismatch prevents coupling to normal-incidence free-space radiation channels, yielding a diverging $Q$ factor at the $\Gamma$ point accompanied by a far-field polarization vortex carrying a topological charge of $-1$ in Fig.~\ref{fig:1}(g), confirming its BIC nature~\cite{Koshelev2018,Liu2019,Huang2023}. We then introduce a lateral spacing perturbation of $P_0 = 20\text{ nm}$, reducing the center-to-center distance between the two nanopillars to $P_x - P_0 = 400\text{ nm}$ in Fig.~\ref{fig:1}(d). This perturbation breaks the even $C_2$ symmetry of $H_z$ and opens a radiation leakage channel into free space, converting the BIC into a finite-$Q$ quasi-BIC without sacrificing its flat dispersion. Next, a longitudinal shift $y_0 = -20\text{ nm}$ is applied to tailor the far-field radiation polarization, as plotted in Fig.~\ref{fig:1}(e), where a negative $y_0$ displaces the left and right nanopillars by $\vert{}y_0\vert{}$ along the $-y$ and $+y$ directions, respectively. A detailed analysis of how $P_0$ and $y_0$ influence the eigenfrequency, $Q$ factor, and CD is provided in Section S3 of the Supplemental Material~\cite{SM}. As seen in Figs.~\ref{fig:1}(h) and 1(i), this longitudinal offset drives the far-field polarization near the $\Gamma$ point from weak to strong circular selectivity, giving rise to a high-$Q$ chiral quasi-BZF-BIC. As a whole, period doubling, lateral perturbation, and longitudinal offset bring a flat guided mode from below the light line into a far-field-accessible, helicity-selective resonance, laying the groundwork for angle-robust nonlinear conversion.

\section{Angular robustness and helicity selectivity of the resonance}

\begin{figure*}[htbp]
\centering
\includegraphics[width=0.7\linewidth]{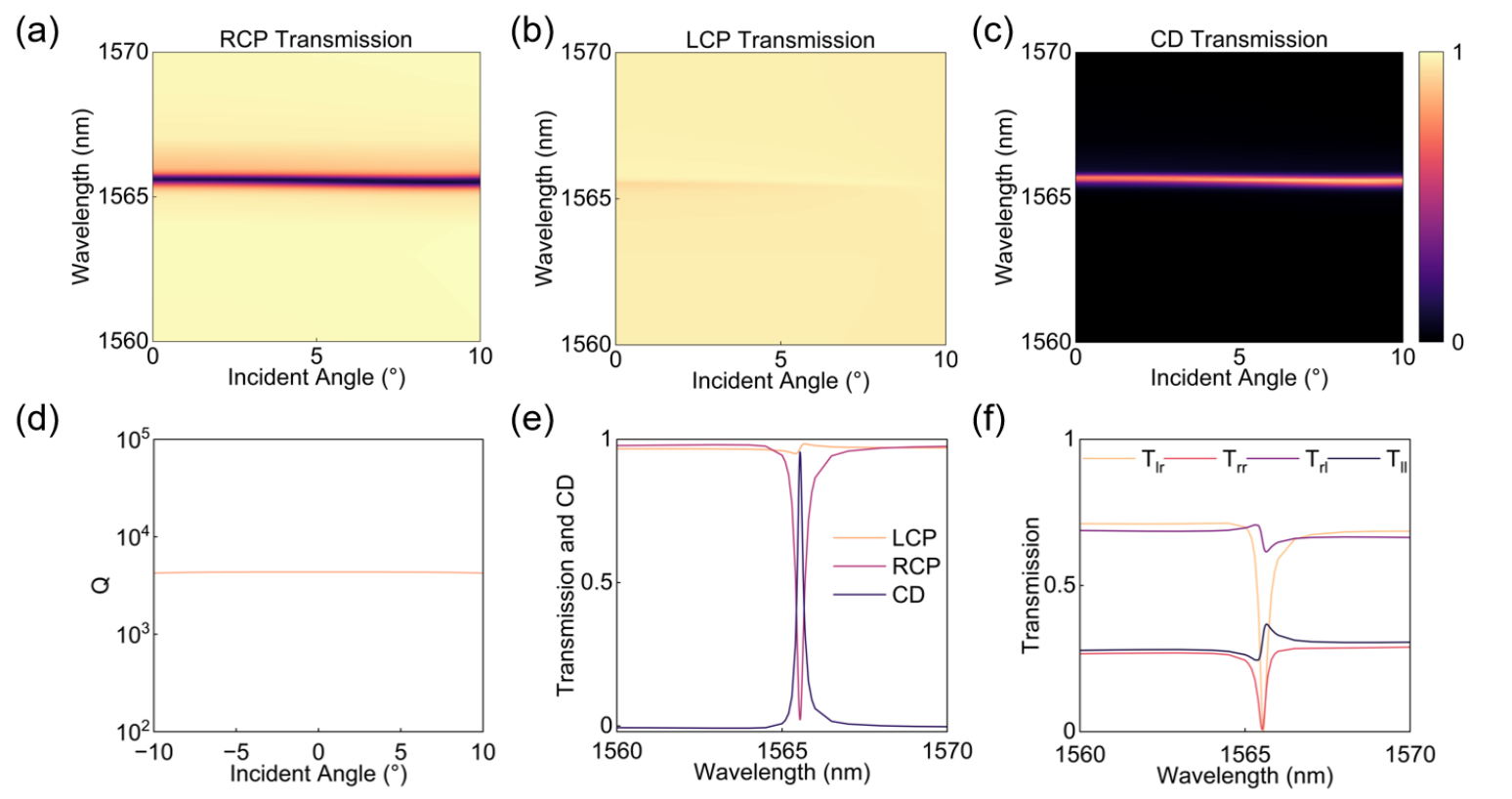}
\caption{\small Angular robustness and helicity selectivity of the chiral flatband resonance. (a), (b) Angle-resolved transmission spectra under RCP and LCP incidence, respectively. (c) Angle-resolved CD spectrum. (d) Evolution of the $Q$ factor as a function of the incident angle. (e) LCP and RCP transmission spectra along with the corresponding CD spectrum at an incident angle of $5^\circ$. (f) Spectra of the four circular polarization channels ($T_{lr}$, $T_{rr}$, $T_{rl}$, and $T_{ll}$) derived from the Jones matrix at $5^\circ$ incidence.}
\label{fig:2}
\end{figure*}

Building on the eigenmode analysis, we examine the linear spectral response of the dual-Z-shaped metasurface. Figures~\ref{fig:2}(a) and 2(b) present the angle-resolved transmission spectra under RCP and LCP excitation in the $y$--$z$ plane, respectively. A pronounced narrowband transmission dip appears near the resonant wavelength under RCP incidence, whereas the spectral response under LCP excitation remains weak, reflecting asymmetric coupling of the quasi-BIC to opposite circular polarizations. Moreover, as the incident angle increases from $0^\circ$ to $10^\circ$, the resonant wavelength shifts by only $\sim 0.1$~nm, confirming the low angular dispersion of the flatband mode.

To quantify this helicity selectivity,we calculate the circular dichroism (CD) spectrum, defined as~\cite{Sun2026Ref24},
\begin{equation}
\label{eq:1}
\mathrm{CD}=\frac{T_{\mathrm{LCP}}-T_{\mathrm{RCP}}}{T_{\mathrm{LCP}}+T_{\mathrm{RCP}}},
\end{equation}
where $T_{\mathrm{LCP}}$ and $T_{\mathrm{RCP}}$ denote the total transmissions under LCP and RCP illumination, respectively. As shown in Fig.~\ref{fig:2}(c), a strong CD branch tracks the nearly horizontal resonance across the entire investigated angular range, maintaining a high transmission contrast between the two polarizations. Meanwhile, the $Q$ factor stays near $4.3 \times 10^3$ with a variation of only 2.6\% from $0^\circ$ to $10^\circ$ in Fig.~\ref{fig:2}(d), verifying that low angular dispersion coexists smoothly with stable high-$Q$ confinement and strong helicity selectivity. Figure~\ref{fig:2}(e) highlights the transmission and CD spectra at an incident angle of $5^\circ$. At the resonant wavelength of 1565.5 nm, RCP transmission is sharply suppressed while LCP light passes through with high transmission, yielding a CD peak approaching unity. As revealed by the multipolar decomposition in Section S4 of the Supplemental Material~\cite{SM}, this spectral contrast stems from distinct multipolar excitations under opposite handedness, demonstrating that even at the same frequency, RCP and LCP pumps drive the chiral quasi-BIC with markedly different strengths. Figure~\ref{fig:2}(f) plots the four circular-polarization transmission channels, with the full Jones-matrix decomposition provided in Section S5 of the Supplemental Material~\cite{SM}; see also Ref.~\cite{Menzel2010} therein. Near resonance, both the co-polarized and cross-polarized channels exhibit noticeable handedness contrast, indicating that both types of channels contribute to the overall CD response. Taken together with the far-field polarization distribution, this strong optical chirality originates from selective radiative coupling induced by structural symmetry breaking, establishing a solid foundation for the helicity-selective nonlinear response.

\section{Angle-robust, helicity-selective resonantly enhanced SHG}

Building on the high-$Q$ chiral flatband resonance, we proceed to investigate SHG from the dual-Z-shaped metasurface. The noncentrosymmetric crystal structure of 3R-MoS$_2$ permits electric-dipole second-order nonlinear responses, so the second-order nonlinear polarization induced by the fundamental electric field can be written as
\begin{equation}
\label{eq:2}
\mathbf{P}^{(2)}(2\omega)=\varepsilon_0\boldsymbol{\chi}^{(2)}\mathbf{E}(\omega)\mathbf{E}(\omega),
\end{equation}

\noindent where $\varepsilon_0$ is the vacuum permittivity and $\boldsymbol{\chi}^{(2)} = \boldsymbol{\chi}^{(2)}(2\omega; \omega, \omega)$ is the second-order nonlinear susceptibility tensor. In the chosen crystal coordinate system, the contracted $\boldsymbol{\chi}^{(2)}$ matrix of 3R-MoS$_2$ takes the form~\cite{Zograf2024Ref27,Wang2025Ref35,Fan2025}
\begin{equation}
\label{eq:3}
\boldsymbol{\chi}^{(2)}=
\begin{pmatrix}
0&0&0&0&\chi^{(2)}_{xxz}&\chi^{(2)}_{xxy}\\
\chi^{(2)}_{yxx}&-\chi^{(2)}_{yyy}&0&\chi^{(2)}_{yyz}&0&0\\
\chi^{(2)}_{zxx}&\chi^{(2)}_{zyy}&\chi^{(2)}_{zzz}&0&0&0
\end{pmatrix},
\end{equation}

\noindent with nonzero tensor components $\chi_{xxy}^{(2)} = \chi_{yxx}^{(2)} = \chi_{yyy}^{(2)}$ (where the minus sign on the $yyy$ term is explicitly retained in the matrix), $\chi_{xxz}^{(2)} = \chi_{yyz}^{(2)}$, $\chi_{zxx}^{(2)} = \chi_{zyy}^{(2)}$, and $\chi_{zzz}^{(2)}$. The wavelength dependence of these coefficients is provided in Section S6 of the Supplemental Material~\cite{SM}. Expanding Eq.~\eqref{eq:2} in component form gives
\begin{equation}
\label{eq:4}
\begin{pmatrix}P_x^{(2)}(2\omega)\\ P_y^{(2)}(2\omega)\\ P_z^{(2)}(2\omega)\end{pmatrix}
=\varepsilon_0\boldsymbol{\chi}^{(2)}
\begin{pmatrix}
E_x^2(\omega)\\ E_y^2(\omega)\\ E_z^2(\omega)\\
2E_y(\omega)E_z(\omega)\\ 2E_x(\omega)E_z(\omega)\\ 2E_x(\omega)E_y(\omega)
\end{pmatrix},
\end{equation}

\noindent which accounts for both in-plane and out-of-plane electric-field contributions and highlights how SHG depends on local field enhancement and its coupling to the material susceptibility tensor. We perform the calculations under the undepleted-pump approximation, neglecting back-action from the generated harmonic onto the fundamental field~\cite{Nauman2021Ref46,Tu2024}. First, the electromagnetic field distribution at $\omega$ is solved to evaluate $\mathbf{P}^{(2)}(2\omega)$ inside 3R-MoS$_2$ via Eq.~\eqref{eq:4}. This polarization then acts as a source term to compute the radiated field at $2\omega$. The output SHG power is obtained by integrating the time-averaged Poynting vector over the output monitor plane,
\begin{equation}
\label{eq:5}
P_{\mathrm{SH}}=\int_S\frac{1}{2}\operatorname{Re}\!\left[\mathbf{E}(2\omega)\times\mathbf{H}^{*}(2\omega)\right]\cdot\mathbf{n}\,\mathrm{d}S,
\end{equation}

\noindent where $S$ denotes the monitor surface and $\mathbf{n}$ is the outward unit normal vector. The SHG conversion efficiency is then defined as
\begin{equation}
\label{eq:6}
\eta_{\mathrm{SHG}}=\frac{P_{\mathrm{SH}}}{P_{\mathrm{pump}}},
\end{equation}

\noindent with $P_{\mathrm{pump}}$ being the incident fundamental power illuminating a single supercell.

\begin{figure}[htbp]
\centering
\includegraphics[width=0.95\linewidth]{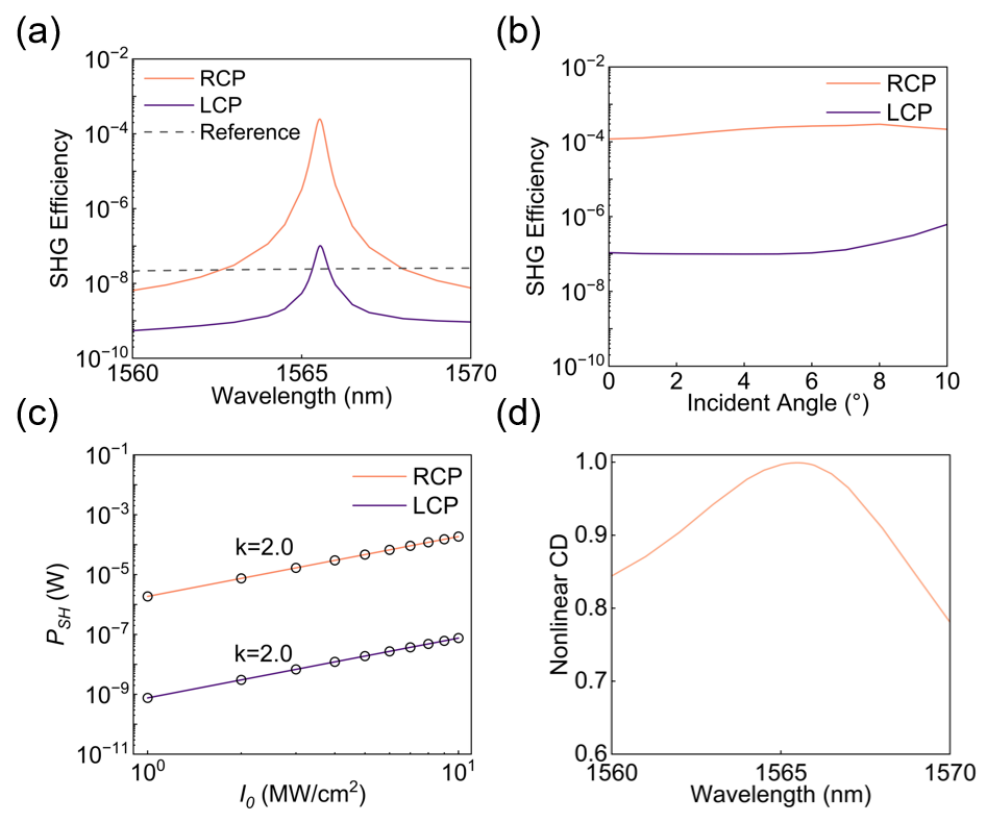}
\caption{\small Angle-robust, helicity-selective SHG enhanced by the chiral flatband resonance. (a) SHG conversion efficiency spectra under RCP and LCP excitation at the incident angle of $5^\circ$. The gray dashed line denotes the reference efficiency of an unpatterned 3R-MoS$_2$ film under identical pumping. (b) SHG conversion efficiency as a function of incident angle under RCP and LCP excitation at a fixed fundamental wavelength of 1565.5 nm. (c) Log--log plot of SHG output power versus incident pump intensity $I_0$ at resonance. (d) Nonlinear CD spectrum. In (a), (b), and (d), the pump intensity is fixed at $I_0 = 1\text{ MW/cm}^2$.}
\label{fig:3}
\end{figure}

Figure~\ref{fig:3}(a) shows the SHG efficiency under RCP and LCP excitation as a function of the fundamental pump wavelength, alongside an unpatterned 3R-MoS$_2$ film reference (gray dashed line) under identical pumping conditions. Whereas the unpatterned film remains on the order of $10^{-8}$, the metasurface exhibits a sharp resonance peak near 1565.5 nm. At a pump intensity of $I_0 = 1\text{ MW/cm}^2$ under RCP excitation, the peak efficiency reaches $\sim 2 \times 10^{-4}$, roughly four orders of magnitude above the unpatterned reference. This strong boost arises from resonant confinement of the fundamental field by the chiral quasi-BIC, which amplifies the nonlinear polarization source inside the 3R-MoS$_2$ nanopillars. Under LCP excitation, the resonant enhancement is much weaker, peaking at only $\sim 10^{-7}$---three orders of magnitude below the RCP case. As confirmed by the near-field electric-field distributions in Section S7 of the Supplemental Material~\cite{SM}, this stark contrast directly mirrors the asymmetric coupling of opposite circular polarizations into the resonant mode, converting linear helicity selectivity into a giant nonlinear output difference. Figure~\ref{fig:3}(b) examines the angular robustness of this response at a fixed fundamental wavelength of 1565.5 nm. As the incident angle increases from $0^\circ$ to $10^\circ$ in the $y$--$z$ plane, the RCP-pumped SHG efficiency varies only mildly and remains on the order of $10^{-4}$, staying orders of magnitude higher than the LCP-pumped response across the entire angular span. Figure~\ref{fig:3}(c) plots the SHG power at resonance against pump intensity $I_0$. When $I_0$ increases from $1$ to $10\text{ MW/cm}^2$, both circular polarizations follow a clean quadratic scaling while preserving their large efficiency contrast. Under the undepleted-pump approximation, $\lvert\mathbf{E}(\omega)\rvert \propto I_0^{1/2}$ implies $\lvert\mathbf{P}^{(2)}(2\omega)\rvert \propto I_0$, $P_{\mathrm{SH}} \propto I_0^2$, and $\eta_{\mathrm{SHG}} \propto I_0$, matching the numerical slopes ($k = 2.0$) precisely. Over this intensity range, the output power rises from $\sim 1.8 \times 10^{-6}\text{ W}$ to $\sim 1.8 \times 10^{-4}\text{ W}$ under RCP excitation, and from $\sim 7.5 \times 10^{-10}\text{ W}$ to $\sim 7.5 \times 10^{-8}\text{ W}$ under LCP pumping.

To quantify the helicity selectivity of the SHG process, we define the nonlinear CD as
\begin{equation}
\label{eq:7}
\mathrm{CD}_{\mathrm{NL}}=\frac{\eta_{\mathrm{RCP}}-\eta_{\mathrm{LCP}}}{\eta_{\mathrm{RCP}}+\eta_{\mathrm{LCP}}},
\end{equation}

\noindent where $\eta_{\mathrm{RCP}}$ and $\eta_{\mathrm{LCP}}$ denote the SHG conversion efficiencies under RCP and LCP excitation, respectively. As plotted in Fig.~\ref{fig:3}(d), $\mathrm{CD}_{\mathrm{NL}}$ approaches unity near resonance, consistent with the three-order-of-magnitude efficiency contrast between opposite pumps.

\section{Azimuth-Dependent Optical Response and Intrinsic Structural Chirality}

We finally examine how the optical chirality depends on the in-plane direction of incidence. With the incident angle fixed at $5^\circ$, we sweep the azimuthal angle $\varphi$, defined as the angle between the in-plane projection of the incident wavevector and the positive $x$ axis, such that $0^\circ$ and $90^\circ$ correspond to the $x$--$z$ and $y$--$z$ planes, respectively.

\begin{figure}[htbp]
\centering
\includegraphics[width=0.95\linewidth]{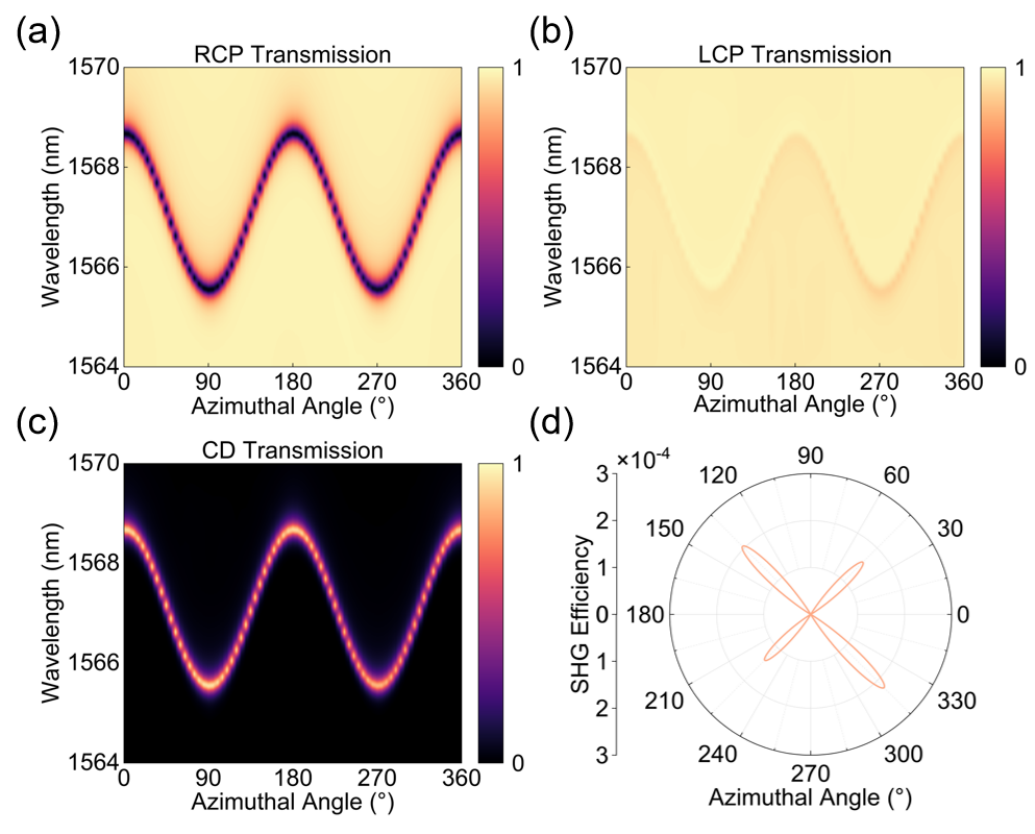}
\caption{\small Azimuth-dependent optical response of the metasurface. (a), (b) Azimuth-resolved transmission spectra under RCP and LCP excitation, respectively, at a fixed incident angle of $5^\circ$. (c) Azimuth-resolved transmission CD spectrum at $5^\circ$ incidence. (d) Polar plot of the RCP-pumped SHG conversion efficiency versus azimuthal angle at a fixed fundamental wavelength of 1567.5 nm, an incident angle of $5^\circ$, and a pump intensity of $I_0 = 1\text{ MW/cm}^2$.}
\label{fig:4}
\end{figure}

Figures~\ref{fig:4}(a) and 4(b) display the azimuth-resolved transmission spectra under RCP and LCP excitation. As the azimuthal angle rotates from $0^\circ$ to $360^\circ$, the resonant wavelength shifts periodically with an approximate $180^\circ$ period across 1565.5--1568.7 nm, reflecting the in-plane dispersion anisotropy of the flatband mode. Despite this spectral shift, a pronounced transmission dip persists under RCP excitation, whereas the LCP response stays weak throughout. As shown in Fig.~\ref{fig:4}(c), the high-CD branch tracks the moving resonance and retains the same sign across the entire azimuthal span, confirming a consistent helicity preference. This behavior follows directly from the far-field polarization map in Fig.~\ref{fig:1}(i), where the lateral spacing perturbation and longitudinal offset break the structural symmetry to enforce a uniform handedness around the $\Gamma$ point. Consequently, the chirality arises intrinsically from the metasurface geometry rather than requiring a specific azimuthal incidence angle, relaxing alignment requirements for helicity-selective operation~\cite{Chen2023Ref02}.

Note that this azimuthal invariance refers specifically to the sign of the helicity preference, not to the resonant wavelength or fixed-wavelength SHG output. To evaluate the impact of resonance detuning, we track the RCP-pumped SHG efficiency versus azimuthal angle at a fixed pump wavelength of 1567.5 nm, chosen within the tuning range above in Fig.~\ref{fig:4}(d). The resulting multilobed polar pattern reflects the azimuthal detuning of the resonance relative to the fixed pump wavelength, providing an additional degree of freedom to modulate the SHG output while preserving the underlying circular-polarization selectivity.

\section{Conclusions}

In conclusion, we have proposed and numerically demonstrated a dual-Z-shaped 3R-MoS$_2$ metasurface supporting chiral flatband resonances, achieving low angular dispersion, high-$Q$ confinement, and strongly helicity-selective SHG within the designated incidence plane. Brillouin zone folding preserves the flat dispersion of the original guided mode, while structural symmetry perturbations tailor both its radiative coupling and polarization response. As a result, the flatband suppresses sensitivity to variations in the incident angle, and the chiral quasi-BZF-BIC couples asymmetrically to opposite circularly polarized pumps, producing starkly different local field enhancements that the second-order nonlinearity of 3R-MoS$_2$ converts into high-contrast harmonic output. Far-field polarization maps and azimuthal analyses further confirm that the metasurface retains the same handedness preference across the investigated azimuthal range, demonstrating that its circular polarization selectivity does not rely on a specific azimuthal incidence angle. These findings show that flatband engineering can improve the angular tolerance of high-$Q$ resonances while working in concert with intrinsic structural chirality to control nonlinear frequency conversion. Overall, this work establishes a practical design strategy for angle-robust, helicity-selective nonlinear metasurfaces, advancing flat-optics platforms for integrated photonic systems, biochemical sensing, and nonclassical light generation.

\begin{acknowledgments}
	
This work was supported by the National Natural Science Foundation of China (Grants No. 12304420, No. 12264028, and No. 12364045), the Natural Science Foundation of Jiangxi Province (Grants No.20262BAC240253, and No. 20253BAC260002), and the Young Elite Scientists Sponsorship Program by JXAST (Grants No. 2023QT11 and 2025QT04).
	
\end{acknowledgments}

\section*{Data availability}

The data that support the findings of this article are not publicly available. The data are available from the authors upon reasonable request.


%

\end{document}